\documentclass[a4paper,onecolumn,11pt]{quantumarticle}
\pdfoutput=1

\usepackage[utf8]{inputenc}
\usepackage[english]{babel}
\usepackage[T1]{fontenc}
\usepackage{amsmath,amssymb,amsthm}
\usepackage{braket}
\usepackage{adjustbox}
\usepackage[numbers,sort&compress]{natbib}
\usepackage{hyperref}
\usepackage{xcolor}

\usepackage{tikz}
\usetikzlibrary{quantikz2}
\usetikzlibrary{shapes,decorations.pathreplacing,calligraphy}

\newtheorem{theorem}{Theorem}
\newtheorem{corollary}{Corollary}
\newcommand{\F}{\mathbb{F}_2}
\newcommand{\rctrl}[1]{\ctrl[style={draw=red,fill=red},wire style={draw=red}]{#1}}

\title{Extended detector error model}
\author{Isaac H. Kim}
\affiliation{Department of Computer Science, University of California, Davis, CA, 95616, USA}

\begin{document}

\maketitle

\begin{abstract}
We propose an extension of the detector error model for designing universal fault-tolerant quantum circuits, which is a natural generalization of \texttt{stim}'s detector error model in the presence of $T$-gates. For many magic state preparation protocols, the model lets us simulate the exact measurement statistics of detectors and logical observables purely from Pauli stabilizer operations. This leads to a fast sampling method and a framework for finding Clifford corrections. We provide an open-source implementation, \texttt{xtim}.
\end{abstract}

\section{Introduction}
\label{sec:intro}

One of the most remarkable discoveries in quantum computing is that fault-tolerant quantum computation is possible~\cite{shor1996fault,aharonov2008fault,knill1998resilient,kitaev2003fault,aliferis2006quantum}. In recent years, many experiments have demonstrated the different facets of fault-tolerant quantum computation: the suppression of the logical error rate with the code distance~\cite{google2023suppressing,google2025below}, real-time decoding~\cite{google2025below,caune2026demonstrating}, universal fault-tolerant gate sets~\cite{bluvstein2024logical,salesrodriguez2025experimental}, and the preparation of logical magic states~\cite{Daguerre2025experimental,Rosenfeld2025cultivation}. The natural next step at this point is to consolidate these advances into a single large-scale system with a logical error rate far below the physical error rate.

An important task in building such a machine is decoding, i.e., identifying a correction that reverses the action of the errors up to stabilizers. For Clifford circuits, this problem is formulated in terms of the \emph{detector error model}~\cite{gidney2021stim,derks2025designing}. However, universal quantum computation requires non-Clifford gates~\cite{Bravyi2005} such as the $T$-gate. Methods for simulating such circuits efficiently were developed only recently~\cite{Surti2025msp,wan2026simulating,Li2025soft,Chase2026clifft,Wan2026exact,Simsek2026fast,Koch2026sampling}, and the formulation of the decoding problem has remained largely underexplored (with a notable exception~\cite{delaFuente2026highthreshold}). The main complication is that a circuit-level Pauli error may propagate to a Clifford error, which lies outside the framework of the detector error model. The common approach is to use a surrogate Pauli model, whose effect on the decoding performance is poorly understood. 

The purpose of this paper is to formalize this decoding problem. Recall that, in the absence of $T$-gates, the decoding problem is described by a detector error model~\cite{gidney2021stim,derks2025designing}:
\begin{equation}
    d = De,
    \label{eq:dem}
\end{equation}
where $e$ specifies the error mechanisms, each occurring independently with a known probability, $d$ specifies the detector outcomes, and $D_{ji}=1$ if mechanism $i$ flips detector $j$. The decoder infers a correction $c$ such that $Dc=d$, and the decoding succeeds if $c+e$ preserves the bits associated with the logical information. 

We show that, in the presence of $T$-gates, there is a natural generalization of the detector error model, henceforth called the \emph{extended detector error model}. Importantly, the resulting decoding problem only involves Clifford operations, thus admitting an efficient classical simulation. That this is possible should have been anticipated from the recent works~\cite{Takada2026clifford,Cercelescu2026merlin,delaFuente2026failure,Chan2026diagnosing,BaladaGaggioli2026cultivation}. Nonetheless, we expect our formulation to be useful for two reasons. First, the correction for circuit-level noise is in general not a Pauli correction but a \emph{Clifford correction}; our model provides a framework for finding such a correction. Second, the model can be sampled efficiently for any number of $T$-gates. Indeed, we observe a substantial speedup compared to the other existing methods~\cite{Chase2026clifft,Haenel2026tsim,Fang2026symft,Cercelescu2026merlin}.

The rest of the paper is organized as follows. In Section~\ref{sec:example}, we present a simple example that demonstrates our idea. In Section~\ref{sec:tdepth_one_properties}, we define the circuit family for which the extended detector error model can be obtained. In Section~\ref{sec:xdem}, we introduce the extended detector error model and describe how to sample from it, with and without correction. We also compare the performance to other simulators. We end with a discussion in Section~\ref{sec:discussion}.

\section{A simple example}
\label{sec:example}

\begin{figure*}[!t]
    \centering
    \begin{tabular}{@{}c@{\hspace{0.03\textwidth}}c@{}}
    \scalebox{0.55}{%
    \begin{quantikz}[column sep=0.25cm, row sep={0.7cm,between origins}, baseline={(\tikzcdmatrixname-4-1.center)}]
        \lstick[7]{$\ket{\bar{T}}$} & \gate[style={fill=red!20}]{X} & \gate{T} & \targ{} &  &  &  &  &  &  & \gate{T^{\dagger}} & \ctrl{8} &  &  &  &  &  & \\
         &  & \gate{T} &  & \targ{} &  &  &  &  &  & \gate{T^{\dagger}} &  & \ctrl{7} &  &  &  &  & \\
         &  & \gate{T} &  &  & \targ{} &  &  &  &  & \gate{T^{\dagger}} &  &  & \ctrl{6} &  &  &  & \\
         &  & \gate{T} &  &  &  & \targ{} &  &  &  & \gate{T^{\dagger}} &  &  &  & \ctrl{5} &  &  & \\
         &  & \gate{T} &  &  &  &  & \targ{} &  &  & \gate{T^{\dagger}} &  &  &  &  &  &  & \\
         &  & \gate{T} &  &  &  &  &  & \targ{} &  & \gate{T^{\dagger}} &  &  &  &  &  &  & \\
         &  & \gate{T} &  &  &  &  &  &  & \targ{} & \gate{T^{\dagger}} &  &  &  &  &  &  & \\
        \lstick{$a:\ket{+}$} &  &  & \ctrl{-7} & \ctrl{-6} & \ctrl{-5} & \ctrl{-4} & \ctrl{-3} & \ctrl{-2} & \ctrl{-1} &  &  &  &  &  &  & \meterD{X} & \\
        \lstick{$b:\ket{0}$} &  &  &  &  &  &  &  &  &  &  & \targ{} & \targ{} & \targ{} & \targ{} &  & \meterD{Z} &
    \end{quantikz}%
    } &
    \scalebox{0.55}{%
    \begin{quantikz}[column sep=0.25cm, row sep={0.7cm,between origins}, baseline={(\tikzcdmatrixname-4-1.center)}]
        \lstick[7]{$\ket{\bar{T}}$} &  & \gate{T} & \targ{} &  &  &  &  &  &  & \gate{T^{\dagger}} & \ctrl{8} &  &  &  & \gategroup[9,steps=4,style={dashed,rounded corners,draw=red,inner xsep=2pt},background,label style={label position=above,anchor=north,yshift=0.3cm}]{$E$} & \rctrl{0} &  & \gate[style={fill=red!20}]{X} &  &  & \\
         &  & \gate{T} &  & \targ{} &  &  &  &  &  & \gate{T^{\dagger}} &  & \ctrl{7} &  &  &  &  &  &  &  &  & \\
         &  & \gate{T} &  &  & \targ{} &  &  &  &  & \gate{T^{\dagger}} &  &  & \ctrl{6} &  &  &  &  &  &  &  & \\
         &  & \gate{T} &  &  &  & \targ{} &  &  &  & \gate{T^{\dagger}} &  &  &  & \ctrl{5} &  &  &  &  &  &  & \\
         &  & \gate{T} &  &  &  &  & \targ{} &  &  & \gate{T^{\dagger}} &  &  &  &  &  &  &  &  &  &  & \\
         &  & \gate{T} &  &  &  &  &  & \targ{} &  & \gate{T^{\dagger}} &  &  &  &  &  &  &  &  &  &  & \\
         &  & \gate{T} &  &  &  &  &  &  & \targ{} & \gate{T^{\dagger}} &  &  &  &  &  &  &  &  &  &  & \\
        \lstick{$a:\ket{+}$} &  &  & \ctrl{-7} & \ctrl{-6} & \ctrl{-5} & \ctrl{-4} & \ctrl{-3} & \ctrl{-2} & \ctrl{-1} &  &  &  &  &  &  & \rctrl{-7} & \gate[style={fill=red!20}]{S^{\dagger}} &  &  & \meterD{X} & \\
        \lstick{$b:\ket{0}$} &  &  &  &  &  &  &  &  &  &  & \targ{} & \targ{} & \targ{} & \targ{} &  &  &  & \gate[style={fill=red!20}]{X} &  & \meterD{Z} &
    \end{quantikz}%
    } \\[0.9em]
    \textbf{(a)} & \textbf{(b)}
    \\[1em]
    \scalebox{0.55}{%
    \begin{quantikz}[column sep=0.25cm, row sep={0.7cm,between origins}, baseline={(\tikzcdmatrixname-4-1.center)}]
        \lstick[7]{$\ket{\bar{T}}$} & \gategroup[9,steps=4,style={dashed,rounded corners,draw=red,inner xsep=2pt},background,label style={label position=above,anchor=north,yshift=0.3cm}]{$E$} & \rctrl{0} &  & \gate[style={fill=red!20}]{X} &  & \gate[7]{e^{i\frac{\pi}{8}\bar{Z}}} & \gate[7]{\bar{M}_{X}} & \\
         &  &  &  &  &  &  &  & \\
         &  &  &  &  &  &  &  & \\
         &  &  &  &  &  &  &  & \\
         &  &  &  &  &  &  &  & \\
         &  &  &  &  &  &  &  & \\
         &  &  &  &  &  &  &  & \\
        \lstick{$a:\ket{+}$} &  & \rctrl{-7} & \gate[style={fill=red!20}]{S^{\dagger}} &  &  &  & \meterD{X} & \\
        \lstick{$b:\ket{0}$} &  &  &  & \gate[style={fill=red!20}]{X} &  &  & \meterD{Z} &
    \end{quantikz}%
    } &
    \scalebox{0.55}{%
    \begin{quantikz}[column sep=0.25cm, row sep={0.7cm,between origins}, baseline={(\tikzcdmatrixname-3-1.center)}]
        \lstick{$L:\ket{+}$} & \gategroup[5,steps=6,style={dashed,rounded corners,draw=red,inner xsep=2pt},background,label style={label position=above,anchor=north,yshift=0.3cm}]{$E'$} & \gate[style={fill=red!20}]{S} & \rctrl{0} &  &  & \gate[style={fill=red!20}]{X} &  & \meterD{X} & \\
        \lstick{$\gamma:\ket{+}$} &  &  &  & \rctrl{0} &  &  &  &  & \\
        \lstick{$h:\ket{0}$} &  &  &  &  &  & \gate[style={fill=red!20}]{X} &  &  & \\
        \lstick{$a:\ket{+}$} &  &  & \rctrl{-3} & \rctrl{-2} & \gate[style={fill=red!20}]{S^{\dagger}} &  &  & \meterD{X} & \\
        \lstick{$b:\ket{+}$} &  &  &  &  &  & \gate[style={fill=red!20}]{Z} &  & \meterD{X} &
    \end{quantikz}%
    } \\[0.9em]
    \textbf{(c)} & \textbf{(d)}
    \end{tabular}

    \caption{(a) Verification of the encoded magic state $\ket{\bar{T}}$ in the Steane code, followed by a measurement of a $Z$-type stabilizer using the ancilla $b$. (b) The same circuit with the error pushed to the end. (c) The verification step, in the absence of errors, acts trivially on the state. (d) A purely Clifford circuit equivalent to (c), obtained from conjugation by a non-Clifford gate. Here a Clifford maps the state to a product state. The qubit $L$ reads out the logical measurement, and $\gamma$ and $h$ are the remaining qubits on which the error acts.}
    \label{fig:steane_example}
\end{figure*}
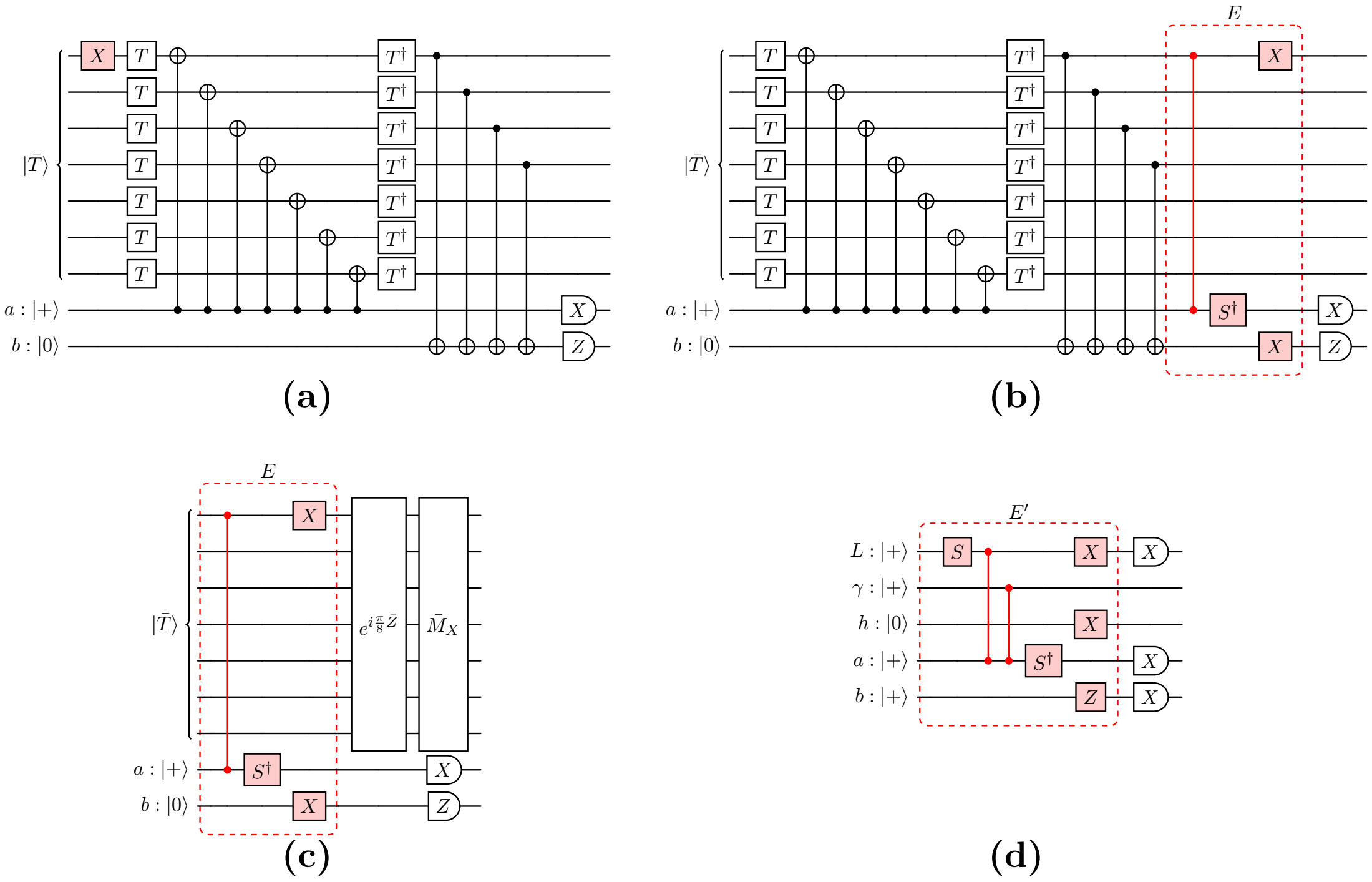

As a warmup, we consider a simple example involving the $[[7,1,3]]$ Steane code~\cite{steane1996multiple}, which is one of the modern workhorses for preparing a magic state~\cite{Gidney2024cultivation,daguerre2025code}. In these protocols, one often measures the stabilizers and the logical $\bar{H}_{XY}=(\bar{X}+\bar{Y})/\sqrt{2}$ operator, where $\bar{X}=X^{\otimes 7}$, $\bar{Z}=Z^{\otimes 7}$, and $\bar{Y}=i\bar{X}\bar{Z}$. Because $\bar{H}_{XY}$ is equivalent to $(T^{\dagger}XT)^{\otimes 7}$ on the code subspace, these protocols can be viewed as measurements of that operator and the stabilizers. In Fig.~\ref{fig:steane_example}(a), we consider a somewhat simplistic version of this circuit, having only a measurement of a single stabilizer and a single round of measurement of $\bar{H}_{XY}$.

In the absence of errors, both measurement outcomes are $+1$. For simplicity, we consider a single $X$ error that may occur at one location; see Fig.~\ref{fig:steane_example}(a). Following Ref.~\cite{Surti2025msp}, this Pauli error can be pushed to a Clifford error at the end of the circuit; see Fig.~\ref{fig:steane_example}(b). The main question at this point is what the logical error rate is. Let us first consider a simpler case in which there is no correction.

Since the encoded state in the absence of errors is $e^{-i\frac{\pi}{8}\bar{Z}}\ket{\bar{+}}$, the fidelity can be estimated by computing an overlap with that state. Of course, this is equivalent to applying $e^{i\frac{\pi}{8}\bar{Z}}$ followed by an $X$-basis measurement; see Fig.~\ref{fig:steane_example}(c). An interesting observation is that the non-Clifford gate that converts $\ket{\bar{+}}$ to $\ket{\bar{T}}$ for the initial state is precisely the inverse of the logical rotation in Fig.~\ref{fig:steane_example}(c). Moreover, conjugating the error by this gate again yields a Clifford error. Thus the measurement statistics are determined by a \emph{Clifford circuit} acting on stabilizer states; see Fig.~\ref{fig:steane_example}(d). In general, an error obtained this way is a Pauli operator times a diagonal Clifford:
\begin{equation}
    \label{eq:error_general_form}
E = P \exp\left( \frac{\pi i}{4} \sum_j \alpha_j \mathcal{Z}_j\right),
\end{equation}
where $P$ is a Pauli, $\alpha_j \in \{-1, 0, +1\}$, and $\mathcal{Z}_j$ is a Pauli of $Z$-type. Thus, the logical error rate can be estimated from a purely Clifford circuit.

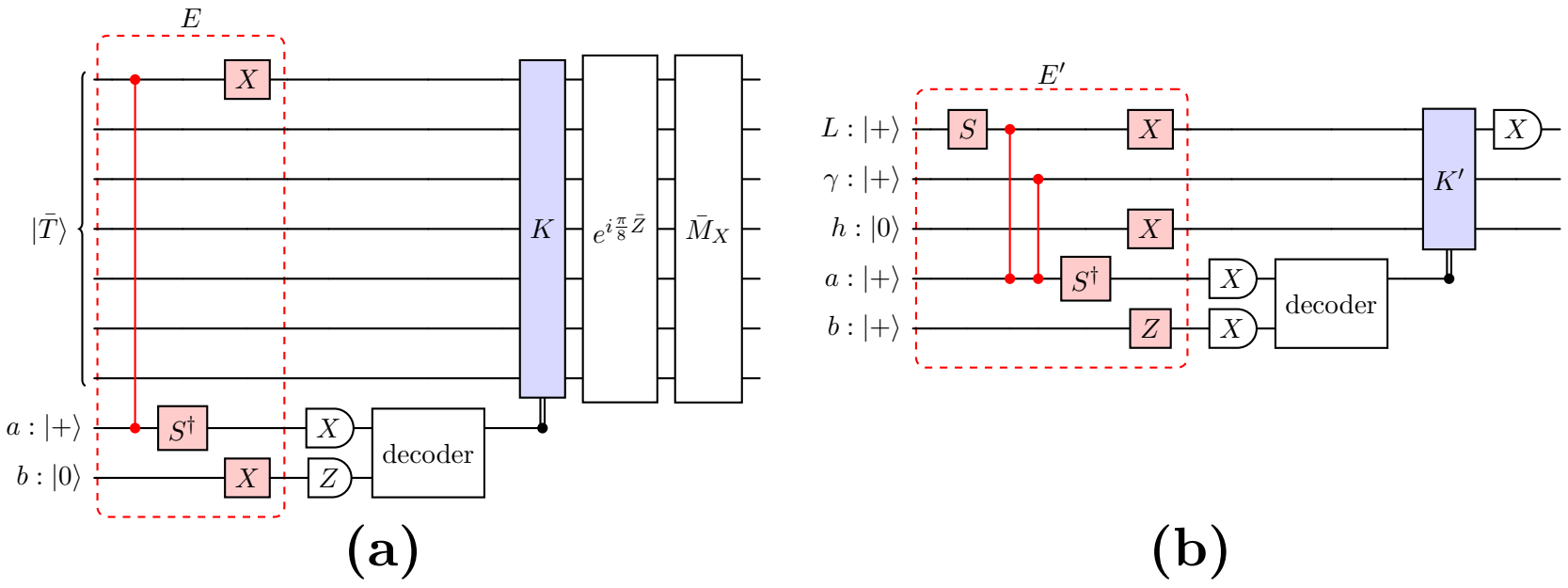
\begin{figure*}[!t]
    \centering
    \begin{tabular}{@{}c@{\hspace{0.02\textwidth}}c@{}}
    \scalebox{0.5}{%
    \begin{quantikz}[column sep=0.25cm, row sep={0.7cm,between origins}, baseline={(\tikzcdmatrixname-4-1.center)}]
        \lstick[7]{$\ket{\bar{T}}$} & \gategroup[9,steps=4,style={dashed,rounded corners,draw=red,inner xsep=2pt},background,label style={label position=above,anchor=north,yshift=0.3cm}]{$E$} & \rctrl{0} &  & \gate[style={fill=red!20}]{X} &  &  &  &  & \gate[7,style={fill=blue!15}]{K} & \gate[7]{e^{i\frac{\pi}{8}\bar{Z}}} & \gate[7]{\bar{M}_{X}} & \\
         &  &  &  &  &  &  &  &  &  &  &  & \\
         &  &  &  &  &  &  &  &  &  &  &  & \\
         &  &  &  &  &  &  &  &  &  &  &  & \\
         &  &  &  &  &  &  &  &  &  &  &  & \\
         &  &  &  &  &  &  &  &  &  &  &  & \\
         &  &  &  &  &  &  &  &  &  &  &  & \\
        \lstick{$a:\ket{+}$} &  & \rctrl{-7} & \gate[style={fill=red!20}]{S^{\dagger}} &  &  & \meterD{X} & \gate[2]{\text{decoder}} &  & \ctrl[vertical wire=c]{-1} & \setwiretype{n} &  & \\
        \lstick{$b:\ket{0}$} &  &  &  & \gate[style={fill=red!20}]{X} &  & \meterD{Z} &  & \setwiretype{n} &  &  &  &
    \end{quantikz}%
    } &
    \scalebox{0.5}{%
    \begin{quantikz}[column sep=0.25cm, row sep={0.7cm,between origins}, baseline={(\tikzcdmatrixname-3-1.center)}]
        \lstick{$L:\ket{+}$} & \gategroup[5,steps=6,style={dashed,rounded corners,draw=red,inner xsep=2pt},background,label style={label position=above,anchor=north,yshift=0.3cm}]{$E'$} & \gate[style={fill=red!20}]{S} & \rctrl{0} &  &  & \gate[style={fill=red!20}]{X} &  &  &  &  & \gate[3,style={fill=blue!15}]{K'} & \meterD{X} & \\
        \lstick{$\gamma:\ket{+}$} &  &  &  & \rctrl{0} &  &  &  &  &  &  &  &  & \\
        \lstick{$h:\ket{0}$} &  &  &  &  &  & \gate[style={fill=red!20}]{X} &  &  &  &  &  &  & \\
        \lstick{$a:\ket{+}$} &  &  & \rctrl{-3} & \rctrl{-2} & \gate[style={fill=red!20}]{S^{\dagger}} &  &  & \meterD{X} & \gate[2]{\text{decoder}} &  & \ctrl[vertical wire=c]{-1} & \setwiretype{n} & \\
        \lstick{$b:\ket{+}$} &  &  &  &  &  & \gate[style={fill=red!20}]{Z} &  & \meterD{X} &  & \setwiretype{n} &  &  &
    \end{quantikz}%
    } \\[0.9em]
    \textbf{(a)} & \textbf{(b)}
    \end{tabular}
    \caption{Decoding the example of Fig.~\ref{fig:steane_example}. (a) In the frame of Fig.~\ref{fig:steane_example}(c), the ancilla outcomes are fed into a decoder, which selects a correction $K$ (blue). The correction is applied before the logical rotation $R=e^{i\frac{\pi}{8}\bar{Z}}$ and the logical measurement. (b) The same circuit in the frame of Fig.~\ref{fig:steane_example}(d). The correction becomes $K'$, which is $K$ in this frame. The correction $K$ can be chosen such that $K'$ is a Clifford correction.}
    \label{fig:steane_decoding}
\end{figure*}

In fact, a correction can be accommodated as well; see Fig.~\ref{fig:steane_decoding}. Since the $X$ error propagates to a Clifford error, the correction applied before the logical measurement may need to be Clifford in general. Indeed, this is the case here; a Pauli correction alone cannot make the logical measurement deterministic, but a Clifford correction can. Thus the decoding problem at hand can be formulated as follows. With some probability (say $p$), a Clifford error is applied to a product state of $\ket{+}$ and $\ket{0}$. Two of the qubits are measured in the $X$-basis. From these outcomes, one can apply a correction $K'$ and measure another qubit in the $X$-basis. A logical error has occurred if the latter outcome is $-1$.

More succinctly, the pertinent information can be summarized as follows. (Here $p=10^{-3}$.)
\begin{verbatim}
qubits       L g a b : |+>     h : |0>
detectors    a b
observables  L
error(0.001) Y_L X_h Z_b  rot -Z_a -Z_g +Z_a*Z_L +Z_a*Z_g
\end{verbatim}
The first three lines specify the initial states, the detectors (measurements that are deterministic in the absence of errors), and the logical observable. The last line is the error mechanism: with probability $10^{-3}$, an error of the form of Eq.~\eqref{eq:error_general_form} occurs, with
\begin{equation}
    P = Y_{L} X_{h} Z_{b}, \qquad \sum_j \alpha_j \mathcal{Z}_j = -Z_a - Z_{\gamma} + Z_a Z_{L} + Z_a Z_{\gamma}.
\end{equation}
The Pauli part flips the detector $b$ directly, whereas the outcome of the detector $a$ becomes random due to the Clifford part. 

Here are the main takeaways from the example. Even though the circuit involves non-Clifford gates, the error detection and the circuit-level decoding can be formulated in a form that only involves Clifford gates acting on stabilizer states. In fact, the Clifford circuit and the stabilizer states assume a particularly simple form; in the absence of errors, the state is a stabilizer product state of the form of $\ket{+\ldots +}\ket{0 \ldots 0}$ and the stabilizer measurements and the logical operator correspond to the $X$-basis measurements on the $\ket{+}$ states. In this picture, the circuit-level noise and correction become operators of the form of Eq.~\eqref{eq:error_general_form}.

These are the key ingredients that are present in our extended detector error model. As we shall see in Section~\ref{sec:tdepth_one_properties}, this framework is applicable to a broader family of circuits. This includes, for instance, a large family of magic state preparation protocols in the literature.

\section{Circuits with commuting rotations}
\label{sec:tdepth_one_properties}

As before, in this section a circuit is assumed to be a sequence of Clifford+$T$ gates without feedforward. Any such circuit can be written as a Clifford followed by Pauli product rotations with angles $\pm\pi/8$~\cite{litinski2019game}. We label the $T$- and $T^{\dagger}$-gates by $g=1,\dots,N$ in time order and denote by $\mathcal{C}$ the Clifford circuit obtained by removing them. Since $T=e^{-i\frac{\pi}{8}Z}$ up to a global phase, moving every rotation to the end yields
\begin{equation}
    U = e^{-i\sigma_N\frac{\pi}{8}Q_N}\cdots e^{-i\sigma_1\frac{\pi}{8}Q_1}\,\mathcal{C},
    \label{eq:U_rotations}
\end{equation}
where $\sigma_g\in \{\pm 1\}$ and $Q_g$ is the Pauli operator obtained by pushing the $Z$ operator of the $g$-th gate through the later Clifford gates. The same applies to other non-Clifford gates such as $\mathsf{CS}$, $\mathsf{CCZ}$, and the controlled-$H$ gate, each of which is, up to a Clifford, a product of commuting $\pi/8$ rotations.

We focus on circuits for which the $Q_g$ commute with each other; in short, we refer to them as circuits with commuting rotations. Note that the commutation condition is determined by the commutation relations of $\{Q_g\}$, which can be checked efficiently. We note that the circuit used in the Steane code example in Section~\ref{sec:example} is in fact a circuit with commuting rotations. An intriguing fact is that many known magic state preparation protocols belong to this family; see Table~\ref{tab:family}.

\begin{figure*}[!t]
    \centering
    \begin{tabular}{@{}c@{\hspace{0.04\textwidth}}c@{}}
    \scalebox{0.8}{%
    \begin{tikzpicture}[baseline=(current bounding box.center)]
  \draw (0.00,-0.00) -- (8.60,-0.00);
  \draw (0.00,-0.50) -- (8.60,-0.50);
  \draw (0.00,-1.00) -- (8.60,-1.00);
  \draw (0.00,-1.50) -- (8.60,-1.50);
  \draw (0.00,-2.00) -- (8.60,-2.00);
  \draw (0.00,-2.50) -- (8.60,-2.50);
  \draw (0.00,-3.00) -- (8.60,-3.00);
  \draw (0.00,-3.50) -- (8.60,-3.50);
  \draw (0.00,-4.00) -- (8.60,-4.00);
  \draw[decorate,decoration={brace,amplitude=4pt}] (-0.05,-3.15) -- (-0.05,0.15) node[midway,left=5pt]{$\ket{\bar{T}}$};
  \node[left] at (-0.05,-3.50) {$a:\ket{+}$};
  \node[left] at (-0.05,-4.00) {$b:\ket{0}$};
  \node[draw,fill=white,minimum width=0.90cm,minimum height=4.38cm,inner sep=0pt] at (0.80,-2.00) {$\mathcal{C}$};
  \fill[green!35] (1.79,-3.50) rectangle (1.91,-0.00);
  \draw (1.79,-3.50) rectangle (1.91,-0.00);
  \node[draw,fill=green!35,minimum size=0.38cm,inner sep=0pt] at (1.85,-0.00) {$Z$};
  \node[draw,fill=green!35,minimum size=0.38cm,inner sep=0pt] at (1.85,-3.50) {$Z$};
  \node[above,font=\scriptsize] at (1.85,0.19) {$\frac{\pi}{8}$};
  \fill[green!35] (2.41,-3.50) rectangle (2.53,-0.50);
  \draw (2.41,-3.50) rectangle (2.53,-0.50);
  \node[draw,fill=green!35,minimum size=0.38cm,inner sep=0pt] at (2.47,-0.50) {$Z$};
  \node[draw,fill=green!35,minimum size=0.38cm,inner sep=0pt] at (2.47,-3.50) {$Z$};
  \fill[green!35] (3.03,-3.50) rectangle (3.15,-1.00);
  \draw (3.03,-3.50) rectangle (3.15,-1.00);
  \node[draw,fill=green!35,minimum size=0.38cm,inner sep=0pt] at (3.09,-1.00) {$Z$};
  \node[draw,fill=green!35,minimum size=0.38cm,inner sep=0pt] at (3.09,-3.50) {$Z$};
  \fill[green!35] (3.65,-3.50) rectangle (3.77,-1.50);
  \draw (3.65,-3.50) rectangle (3.77,-1.50);
  \node[draw,fill=green!35,minimum size=0.38cm,inner sep=0pt] at (3.71,-1.50) {$Z$};
  \node[draw,fill=green!35,minimum size=0.38cm,inner sep=0pt] at (3.71,-3.50) {$Z$};
  \fill[green!35] (4.27,-3.50) rectangle (4.39,-2.00);
  \draw (4.27,-3.50) rectangle (4.39,-2.00);
  \node[draw,fill=green!35,minimum size=0.38cm,inner sep=0pt] at (4.33,-2.00) {$Z$};
  \node[draw,fill=green!35,minimum size=0.38cm,inner sep=0pt] at (4.33,-3.50) {$Z$};
  \fill[green!35] (4.89,-3.50) rectangle (5.01,-2.50);
  \draw (4.89,-3.50) rectangle (5.01,-2.50);
  \node[draw,fill=green!35,minimum size=0.38cm,inner sep=0pt] at (4.95,-2.50) {$Z$};
  \node[draw,fill=green!35,minimum size=0.38cm,inner sep=0pt] at (4.95,-3.50) {$Z$};
  \fill[green!35] (5.51,-3.50) rectangle (5.63,-3.00);
  \draw (5.51,-3.50) rectangle (5.63,-3.00);
  \node[draw,fill=green!35,minimum size=0.38cm,inner sep=0pt] at (5.57,-3.00) {$Z$};
  \node[draw,fill=green!35,minimum size=0.38cm,inner sep=0pt] at (5.57,-3.50) {$Z$};
  \node[draw,fill=green!35,minimum size=0.38cm,inner sep=0pt] at (6.29,-0.00) {$Z$};
  \node[above,font=\scriptsize] at (6.29,0.19) {$-\frac{\pi}{8}$};
  \node[draw,fill=green!35,minimum size=0.38cm,inner sep=0pt] at (6.29,-0.50) {$Z$};
  \node[draw,fill=green!35,minimum size=0.38cm,inner sep=0pt] at (6.29,-1.00) {$Z$};
  \node[draw,fill=green!35,minimum size=0.38cm,inner sep=0pt] at (6.29,-1.50) {$Z$};
  \node[draw,fill=green!35,minimum size=0.38cm,inner sep=0pt] at (6.29,-2.00) {$Z$};
  \node[draw,fill=green!35,minimum size=0.38cm,inner sep=0pt] at (6.29,-2.50) {$Z$};
  \node[draw,fill=green!35,minimum size=0.38cm,inner sep=0pt] at (6.29,-3.00) {$Z$};
  \node[draw,fill=blue!25,minimum size=0.38cm,inner sep=0pt] at (7.19,-3.50) {$X$};
  \node[draw,fill=blue!25,minimum size=0.38cm,inner sep=0pt] at (7.19,-4.00) {$Z$};
    \end{tikzpicture}%
    } &
    \scalebox{0.8}{%
    \begin{tikzpicture}[baseline=(current bounding box.center)]
  \draw (0.00,-0.00) -- (5.70,-0.00);
  \draw (0.00,-0.50) -- (5.70,-0.50);
  \draw (0.00,-1.00) -- (5.70,-1.00);
  \draw (0.00,-1.50) -- (5.70,-1.50);
  \draw (0.00,-2.00) -- (5.70,-2.00);
  \draw (0.00,-2.50) -- (5.70,-2.50);
  \draw (0.00,-3.00) -- (5.70,-3.00);
  \draw (0.00,-3.50) -- (5.70,-3.50);
  \draw (0.00,-4.00) -- (5.70,-4.00);
  \draw[decorate,decoration={brace,amplitude=4pt}] (-0.05,-3.15) -- (-0.05,0.15) node[midway,left=5pt]{$\ket{\bar{T}}$};
  \node[left] at (-0.05,-3.50) {$a:\ket{+}$};
  \node[left] at (-0.05,-4.00) {$b:\ket{0}$};
  \node[draw,fill=white,minimum width=1.80cm,minimum height=4.38cm,inner sep=0pt] at (1.25,-2.00) {\shortstack{noiseless\\circuit}};
  \fill[orange!45] (2.79,-3.50) rectangle (2.91,-0.00);
  \draw (2.79,-3.50) rectangle (2.91,-0.00);
  \node[draw,fill=orange!45,minimum size=0.38cm,inner sep=0pt] at (2.85,-0.00) {$Z$};
  \node[draw,fill=orange!45,minimum size=0.38cm,inner sep=0pt] at (2.85,-3.50) {$Z$};
  \node[above,font=\scriptsize] at (2.85,0.19) {$-\frac{\pi}{4}$};
  \node[draw,fill=orange!45,minimum size=0.38cm,inner sep=0pt] at (3.55,-0.00) {$Z$};
  \node[above,font=\scriptsize] at (3.55,0.19) {$\frac{\pi}{4}$};
  \fill[gray!35] (4.19,-4.00) rectangle (4.31,-0.00);
  \draw (4.19,-4.00) rectangle (4.31,-0.00);
  \node[draw,fill=gray!35,minimum size=0.38cm,inner sep=0pt] at (4.25,-0.00) {$X$};
  \node[draw,fill=gray!35,minimum size=0.38cm,inner sep=0pt] at (4.25,-4.00) {$X$};
  \node[draw,fill=blue!25,minimum size=0.38cm,inner sep=0pt] at (5.15,-3.50) {$X$};
  \node[draw,fill=blue!25,minimum size=0.38cm,inner sep=0pt] at (5.15,-4.00) {$Z$};
    \end{tikzpicture}%
    } \\[0.9em]
    \textbf{(a)} & \textbf{(b)}
    \end{tabular}
    \caption{(a) The circuit in Fig.~\ref{fig:steane_example}(a), written as a Clifford circuit $\mathcal{C}$ followed by Pauli product rotations (green) and the measurements (blue). Following Ref.~\cite{litinski2019game}, a box labeled by a Pauli operator $Q$ and an angle $\varphi$ represents $e^{-i\varphi Q}$. (b) The error in Fig.~\ref{fig:steane_example}(a), pushed to the end of the circuit. It consists of two rotations with angles $\pm\frac{\pi}{4}$ (orange) and a Pauli operator (gray).}
    \label{fig:ppr}
\end{figure*}
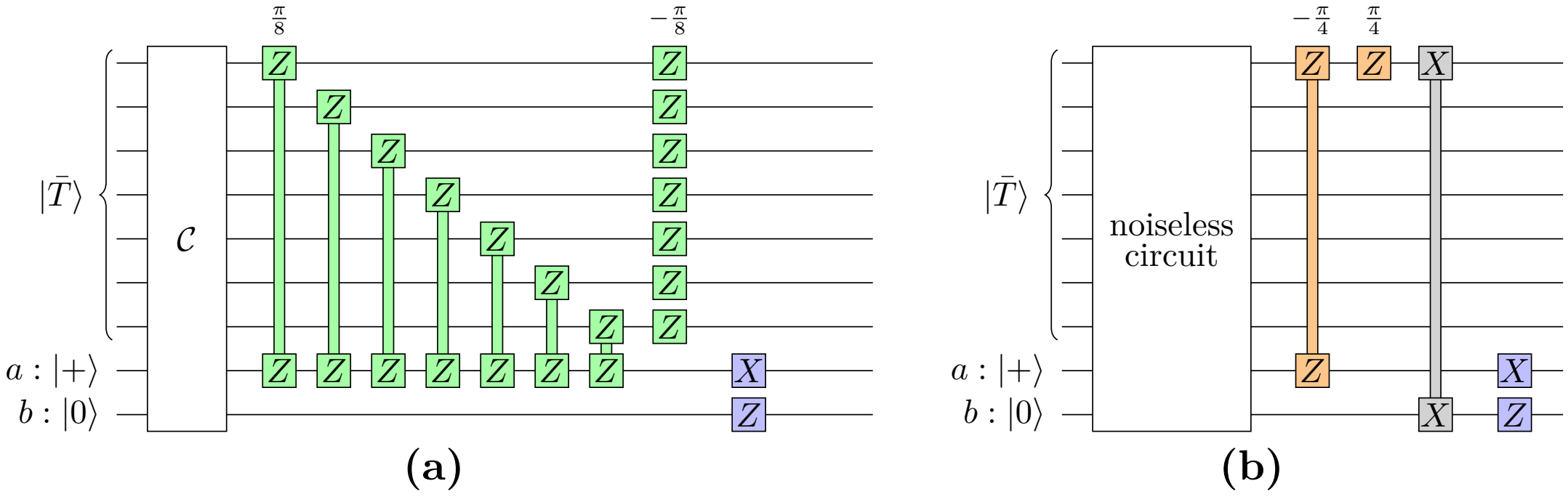

In these circuits, the Pauli errors propagate in a simple way. Consider a Pauli error $P$ and propagate it towards the end of the circuit~\cite{Surti2025msp}. It passes through every $T$- or $T^{\dagger}$-gate it commutes with. Otherwise, the two can be exchanged using the following identity:
\begin{equation}
    e^{-i\sigma_g\frac{\pi}{8}Z}P = P\,e^{i\sigma_g\frac{\pi}{4}Z}\,e^{-i\sigma_g\frac{\pi}{8}Z},
\end{equation}
leaving behind a $\pi/4$ rotation. The later Clifford gates conjugate this rotation to the one generated by $Q_g$, which commutes with all the later $T$- and $T^{\dagger}$-gates. Thus the noisy circuit is equivalent to the noiseless circuit followed by an error of the following form:
\begin{equation}
    E = P'\,\prod_g e^{i\frac{\pi}{4}\alpha_g Q_g},
    \label{eq:pushing}
\end{equation}
where $P'$ is the Pauli obtained by pushing $P$ through the Clifford gates, and $\alpha_g \in \{0,\pm 1\}$ is nonzero only if $P$ anticommutes with the $g$-th gate. This is of the same form as Eq.~\eqref{eq:error_general_form}; see Fig.~\ref{fig:ppr}(b) for an example.

\begin{table}[!t]
    \centering
    \small
    \begin{tabular}{@{}p{0.40\textwidth}p{0.36\textwidth}r@{}}
        \hline
        protocol & non-Clifford gates & number \\
        \hline
        $15$-to-$1$ distillation~\cite{Bravyi2005} & transversal $T$ & $15$ \\
        Cultivation~\cite{Gidney2024cultivation}, $d=3$ & $T$ injection, $H_{XY}$ measurements & $15$ \\
        Cultivation~\cite{Gidney2024cultivation}, $d=5$ & $T$ injection, $H_{XY}$ measurements & $91$ \\
        Code switching~\cite{daguerre2025code} & transversal $T$ & $15$ \\
        Code switching, $[[27,3,3]]$~\cite{Li2026dimjump,Cercelescu2026merlin} & $T$ and $T^{\dagger}$ & $378$ \\
        Code switching, $[[81,3,5]]$~\cite{Li2026dimjump,Cercelescu2026merlin} & $T$ and $T^{\dagger}$ & $1134$ \\
        $\ket{\mathsf{CCZ}}$, $[[8,3,2]]$ code~\cite{campbell2016smallest} & transversal $T$ and $T^{\dagger}$ & $8$ \\
        \hline
    \end{tabular}
    \caption{Magic state preparation protocols for which the rotations commute. The last column is the number of non-Clifford gates.}
    \label{tab:family}
\end{table}

\subsection{Deterministic measurements}
\label{subsec:deterministic}

Suppose we have a protocol for preparing a magic state. How would one estimate the fidelity of these operations? Following the procedure in Section~\ref{sec:example}, we may consider applying a logical non-Clifford gate to the final state followed by a logical Pauli measurement to quantify the error. Such a measurement is preceded by measurements used in the protocol itself, which can detect errors. Based on the measurements of the latter type, one would hope to either postselect or apply a correction. Then the measurements of the former type are needed to quantify the fidelity. 

In the absence of errors, the error-detecting measurements ought to be deterministic; otherwise one would not be able to catch any errors. Note that an individual measurement outcome may be random even in the absence of errors, as in the syndrome measurements of the surface code. In that case, what is deterministic is the parity of several outcomes~\cite{gidney2021stim}. Such a parity is the outcome of a Pauli measurement as well, and we view it as a single error-detecting measurement. For simplicity, let us envision choosing a basis so that these measurements can all be interpreted as single-qubit measurements. This is always possible because a Pauli measurement can be realized by a controlled-Pauli wherein the control acts on an ancilla prepared in $\ket{+}$, followed by its measurement in the $X$-basis. If these measurements are deterministic in the absence of errors, these measurement registers should be in $\ket{+\ldots +}$. Indeed, otherwise the measurement in the $X$-basis will yield different measurement statistics. Below, we refer to these ancillas as the readout qubits.

The measurement that quantifies the fidelity ought to be deterministic as well. Indeed, if the protocol prepares the intended state in the absence of errors, the logical non-Clifford gate brings it to an eigenstate of a logical Pauli operator; see Fig.~\ref{fig:steane_example}(c). Below, we view this gate as a part of the circuit, and assume that the rotations still commute with each other. This is the case for the example in Section~\ref{sec:example}. Thus every measurement can be read out by a readout qubit, which is in $\ket{+}$ in the absence of errors. In Fig.~\ref{fig:steane_example}(d), the qubits $a$, $b$, and $L$ play this role. We refer to the readout qubits whose outcomes are given to the decoder as the detectors, and to the ones that determine whether a logical error has occurred as the observables.

In Section~\ref{sec:example}, such a circuit was brought to a Clifford circuit acting on a product state; see Fig.~\ref{fig:steane_example}(d). On this state, the error is of the form of Eq.~\eqref{eq:error_general_form}, and the only measurements are the ones on the readout qubits. In Section~\ref{sec:xdem}, we show that this is possible for any circuit with commuting rotations whose measurements are deterministic in the absence of errors.

\section{Extended detector error model}
\label{sec:xdem}

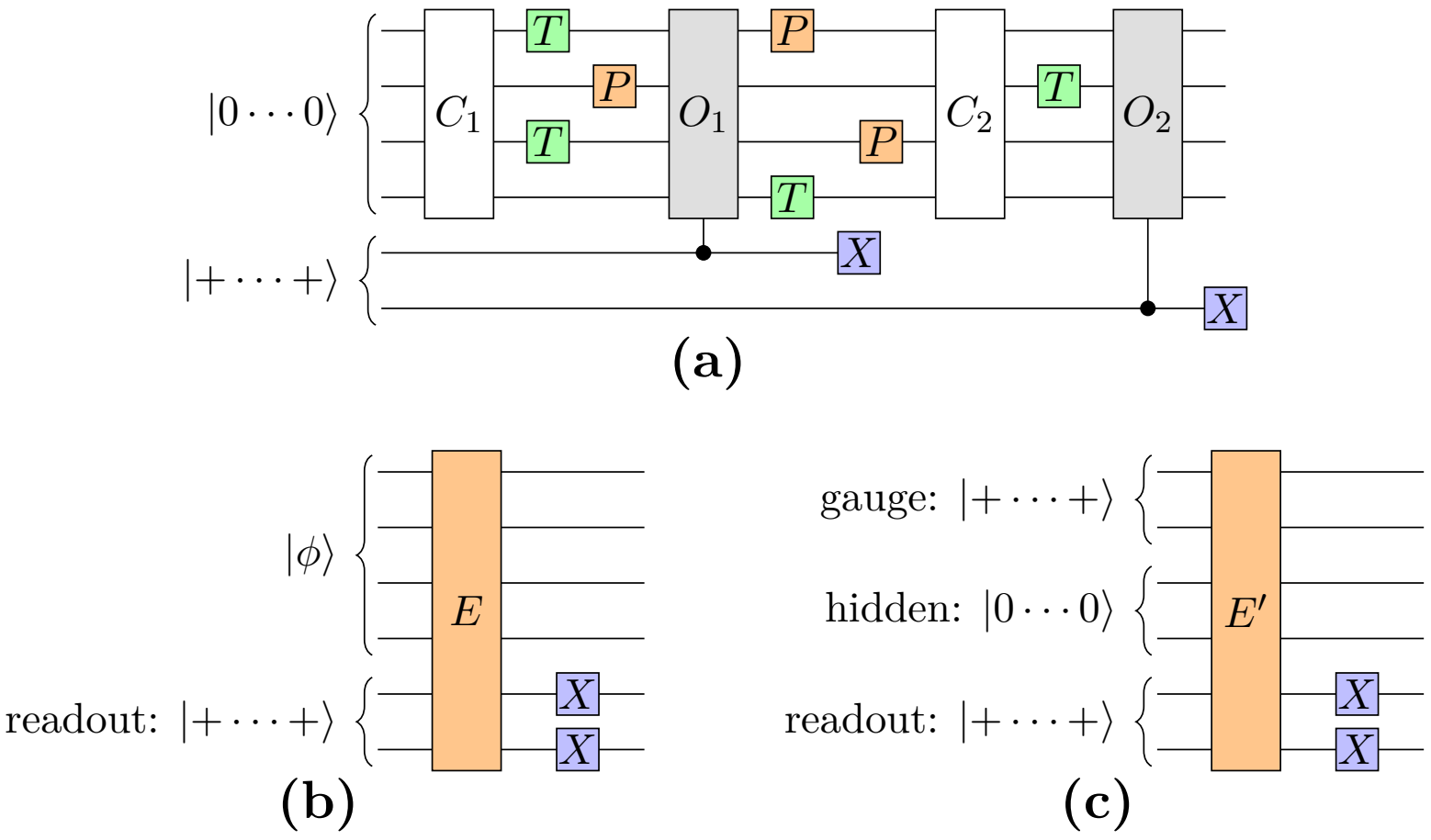
\begin{figure*}[!t]
    \centering
    \begin{tabular}{@{}c@{\hspace{0.06\textwidth}}c@{}}
    \multicolumn{2}{c}{\scalebox{0.8}{%
    \begin{tikzpicture}[baseline=(current bounding box.center)]
  \draw (0.00,0.00) -- (7.60,0.00);
  \draw (0.00,-0.50) -- (7.60,-0.50);
  \draw (0.00,-1.00) -- (7.60,-1.00);
  \draw (0.00,-1.50) -- (7.60,-1.50);
  \draw (0.00,-2.00) -- (4.30,-2.00);
  \draw (0.00,-2.50) -- (7.60,-2.50);
  \draw[decorate,decoration={brace,amplitude=4pt}] (-0.05,-1.65) -- (-0.05,0.15) node[midway,left=5pt]{$\ket{0\cdots 0}$};
  \draw[decorate,decoration={brace,amplitude=4pt}] (-0.05,-2.65) -- (-0.05,-1.85) node[midway,left=5pt]{$\ket{+\cdots +}$};
  \node[draw,fill=white,minimum width=0.62cm,minimum height=1.88cm,inner sep=0pt] at (0.70,-0.75) {$C_1$};
  \node[draw,fill=green!35,minimum size=0.38cm,inner sep=0pt] at (1.50,0.00) {$T$};
  \node[draw,fill=green!35,minimum size=0.38cm,inner sep=0pt] at (1.50,-1.00) {$T$};
  \node[draw,fill=orange!45,minimum size=0.38cm,inner sep=0pt] at (2.10,-0.50) {$P$};
  \draw (2.90,-1.50) -- (2.90,-2.00);
  \fill (2.90,-2.00) circle (0.07);
  \node[draw,fill=gray!25,minimum width=0.62cm,minimum height=1.88cm,inner sep=0pt] at (2.90,-0.75) {$O_1$};
  \node[draw,fill=green!35,minimum size=0.38cm,inner sep=0pt] at (3.70,-1.50) {$T$};
  \node[draw,fill=orange!45,minimum size=0.38cm,inner sep=0pt] at (3.70,0.00) {$P$};
  \node[draw,fill=blue!25,minimum size=0.38cm,inner sep=0pt] at (4.30,-2.00) {$X$};
  \node[draw,fill=orange!45,minimum size=0.38cm,inner sep=0pt] at (4.50,-1.00) {$P$};
  \node[draw,fill=white,minimum width=0.62cm,minimum height=1.88cm,inner sep=0pt] at (5.30,-0.75) {$C_2$};
  \node[draw,fill=green!35,minimum size=0.38cm,inner sep=0pt] at (6.10,-0.50) {$T$};
  \draw (6.90,-1.50) -- (6.90,-2.50);
  \fill (6.90,-2.50) circle (0.07);
  \node[draw,fill=gray!25,minimum width=0.62cm,minimum height=1.88cm,inner sep=0pt] at (6.90,-0.75) {$O_2$};
  \node[draw,fill=blue!25,minimum size=0.38cm,inner sep=0pt] at (7.60,-2.50) {$X$};
    \end{tikzpicture}%
    }} \\[0.9em]
    \multicolumn{2}{c}{\textbf{(a)}} \\[1em]
    \scalebox{0.8}{%
    \begin{tikzpicture}[baseline=(current bounding box.center)]
  \draw (0.00,0.00) -- (2.40,0.00);
  \draw (0.00,-0.50) -- (2.40,-0.50);
  \draw (0.00,-1.00) -- (2.40,-1.00);
  \draw (0.00,-1.50) -- (2.40,-1.50);
  \draw (0.00,-2.00) -- (2.40,-2.00);
  \draw (0.00,-2.50) -- (2.40,-2.50);
  \draw[decorate,decoration={brace,amplitude=4pt}] (-0.05,-1.65) -- (-0.05,0.15) node[midway,left=5pt]{$\ket{\phi}$};
  \draw[decorate,decoration={brace,amplitude=4pt}] (-0.05,-2.65) -- (-0.05,-1.85) node[midway,left=5pt]{readout: $\ket{+\cdots +}$};
  \node[draw,fill=orange!45,minimum width=0.62cm,minimum height=2.88cm,inner sep=0pt] at (0.80,-1.25) {$E$};
  \node[draw,fill=blue!25,minimum size=0.38cm,inner sep=0pt] at (1.80,-2.00) {$X$};
  \node[draw,fill=blue!25,minimum size=0.38cm,inner sep=0pt] at (1.80,-2.50) {$X$};
    \end{tikzpicture}%
    } &
    \scalebox{0.8}{%
    \begin{tikzpicture}[baseline=(current bounding box.center)]
  \draw (0.00,0.00) -- (2.40,0.00);
  \draw (0.00,-0.50) -- (2.40,-0.50);
  \draw (0.00,-1.00) -- (2.40,-1.00);
  \draw (0.00,-1.50) -- (2.40,-1.50);
  \draw (0.00,-2.00) -- (2.40,-2.00);
  \draw (0.00,-2.50) -- (2.40,-2.50);
  \draw[decorate,decoration={brace,amplitude=4pt}] (-0.05,-0.65) -- (-0.05,0.15) node[midway,left=5pt]{gauge: $\ket{+\cdots +}$};
  \draw[decorate,decoration={brace,amplitude=4pt}] (-0.05,-1.65) -- (-0.05,-0.85) node[midway,left=5pt]{hidden: $\ket{0\cdots 0}$};
  \draw[decorate,decoration={brace,amplitude=4pt}] (-0.05,-2.65) -- (-0.05,-1.85) node[midway,left=5pt]{readout: $\ket{+\cdots +}$};
  \node[draw,fill=orange!45,minimum width=0.62cm,minimum height=2.88cm,inner sep=0pt] at (0.80,-1.25) {$E'$};
  \node[draw,fill=blue!25,minimum size=0.38cm,inner sep=0pt] at (1.80,-2.00) {$X$};
  \node[draw,fill=blue!25,minimum size=0.38cm,inner sep=0pt] at (1.80,-2.50) {$X$};
    \end{tikzpicture}%
    } \\[0.9em]
    \textbf{(b)} & \textbf{(c)}
    \end{tabular}
    \caption{(a) A circuit of Clifford gates ($C_1$ and $C_2$, white) and $T$-gates (green), in which errors (orange) may occur at any location. Each readout qubit controls a Pauli operator ($O_1$ and $O_2$, gray) and is then measured in the $X$-basis (blue), possibly in the middle of the circuit. This amounts to measuring that Pauli operator. (b) In the absence of errors, the output is a product of a state $\ket{\phi}$ and the readout qubits in $\ket{+\cdots +}$. The errors are pushed to the end, where they become a Clifford $E$. (c) The extended detector error model. The state is a product state, and the error $E'$ is of the form of Eq.~\eqref{eq:error_general_form}.}
    \label{fig:construction}
\end{figure*}

We consider a circuit whose rotations commute, undergoing a stochastic Pauli error; see Fig.~\ref{fig:construction}(a). As in Section~\ref{subsec:deterministic}, every measurement is a single-qubit measurement on a readout qubit, whose outcome is deterministic in the absence of errors. Note that these measurements may be interleaved with the gates. For instance, in magic state cultivation~\cite{Gidney2024cultivation}, the measurements of the stabilizers and of the logical $\bar{H}_{XY}$ are repeated many times. Nonetheless, no quantum gate acts on a readout qubit after it is measured, and thus every measurement can be deferred to the end of the circuit. In this context, the outcomes of the readout qubits are the detectors and the observables. Our goal is to convert this circuit to a product state undergoing errors of the form of Eq.~\eqref{eq:error_general_form}, followed by the same single-qubit measurements. This can be done in three steps.

First, we convert the circuit to commuting rotations. As in Section~\ref{sec:tdepth_one_properties}, the circuit can be written as $U=R\,\mathcal{C}$, where $\mathcal{C}$ is a Clifford and $R$ is the product of the rotations in Eq.~\eqref{eq:U_rotations}. Here the circuit acts on the readout qubits as well, and their preparation in $\ket{+}$ is viewed as a part of $\mathcal{C}$. Each error can be pushed to the end of the circuit, where it becomes an error of the form of Eq.~\eqref{eq:pushing}. Moreover, in the absence of errors, every readout qubit is in $\ket{+}$ at the end of the circuit. Thus the errors act on the following state:
\begin{equation}
    \ket{\Psi}=\ket{\phi}\otimes\ket{+\cdots +},
    \label{eq:frame_state}
\end{equation}
where $\ket{\phi}$ is the state of the other qubits and the second factor is the state of the readout qubits; see Fig.~\ref{fig:construction}(b). Note that $\ket{\phi}$ is not a stabilizer state in general. In the example of Section~\ref{sec:example}, this is the circuit in Fig.~\ref{fig:steane_example}(c).

Second, we show that the measurement statistics are determined by the stabilizer state $\mathcal{C}\ket{0\cdots 0}$, i.e., the output of the circuit with the $T$-gates removed. We denote by $E$ the product of the errors that occurred, which is again a Pauli times a product of $\pi/4$ rotations generated by the $Q_g$. Note that the argument below only relies on this form of $E$. In fact, it applies equally well to any Pauli times a product of $\pi/4$ rotations generated by products of the $Q_g$. This will be useful when we discuss corrections. The joint distribution of the outcomes is determined by the expectation values of $E^{\dagger}X[J]E$ in the state $\ket{\Psi}$ over all sets $J$ of readout qubits, where $X[J]$ is the product of the $X$ operators on $J$. To see why, let $n$ be the number of readout qubits, and let $x\in\F^n$ be a bit string that specifies their outcomes; $x_j=1$ if the outcome of the $j$-th readout qubit is $-1$. The probability of obtaining $x$ is the expectation value of the projector $\prod_j \frac{1}{2}(1+(-1)^{x_j}X_j)$, which can be expanded as follows:
\begin{equation}
    \frac{1}{2^n}\sum_{J}(-1)^{\sum_{j\in J}x_j}\,\bra{\Psi}E^{\dagger}X[J]E\ket{\Psi}.
    \label{eq:joint}
\end{equation}
Since $E$ is a Clifford, $E^{\dagger}X[J]E$ is again a Pauli. In fact, it can be written in the form of $E^{\dagger}X[J]E = c\, X[J]\prod_{g\in B}Q_g$, where $B$ is the set of $g$ such that $Q_g$ anticommutes with $X[J]$ and the rotation generated by $Q_g$ appears in $E$ an odd number of times, and $c\in\{\pm 1,\pm i\}$. We now use two facts. First, $X[J]$ stabilizes $\ket{\Psi}$. Second, $\ket{\Psi}=R\,\mathcal{C}\ket{0\cdots 0}$ and $R$ commutes with every $Q_g$. Thus the expectation value is
\begin{equation}
    \bra{\Psi}E^{\dagger}X[J]E\ket{\Psi}
    = c\,\bra{\Psi}\prod_{g\in B}Q_g\ket{\Psi}
    = c\,\bra{0\cdots 0}\mathcal{C}^{\dagger}\Big(\prod_{g\in B}Q_g\Big)\mathcal{C}\ket{0\cdots 0}.
    \label{eq:expectation}
\end{equation}
Note the right-hand side is the expectation value of a Pauli operator in $\mathcal{C}\ket{0\cdots 0}$, and $R$ no longer appears.

Third, we replace $\mathcal{C}\ket{0\cdots 0}$ by a product state; see Fig.~\ref{fig:construction}(c). Since the $Q_g$ commute with each other, there is a Clifford that maps this state to a product of $\ket{+}$ and $\ket{0}$ states, and every $Q_g$ to a $Z$-type operator up to a sign. The qubits that are mapped to $\ket{+}$ are the \emph{gauge qubits}, and the ones that are mapped to $\ket{0}$ are the \emph{hidden qubits}. For instance, the qubits $\gamma$ and $h$ in Fig.~\ref{fig:steane_example}(d) are a gauge qubit and a hidden qubit, respectively. Note that this Clifford acts on all the qubits, including the readout qubits. In the model, each readout qubit is represented by an additional qubit in $\ket{+}$, which we again refer to as a readout qubit. Thus each $Q_g$ is replaced by the following operator:
\begin{equation}
    \mathcal{Z}_g = (-1)^{b_g}\,Z[M_g]\,Z[G_g]\,Z[H_g],
    \label{eq:model_axis}
\end{equation}
where $M_g$ is the set of readout qubits whose $X$ operator anticommutes with $Q_g$, $G_g$ and $H_g$ are the sets of gauge and hidden qubits on which the image of $Q_g$ acts, and $b_g\in\{0,1\}$ is its sign. Here $Z[M_g]$ is the product of the $Z$ operators on $M_g$. Similarly, each error of the form of Eq.~\eqref{eq:pushing} is replaced by the following operator:
\begin{equation}
    E' = X[\chi]\,Z[f]\prod_g e^{i\frac{\pi}{4}\alpha_g\mathcal{Z}_g},
    \label{eq:mechanism}
\end{equation}
where $f$ is the set of readout qubits whose $X$ operator anticommutes with $P'$, and $\chi$ is a set of gauge and hidden qubits such that $X[\chi]$ anticommutes with $\mathcal{Z}_g$ if and only if $P'$ anticommutes with $Q_g$. This is of the form of Eq.~\eqref{eq:error_general_form}.

The end result is the \emph{extended detector error model}. It is a product state of $n$ readout qubits and $r$ gauge qubits in $\ket{+}$, and hidden qubits in $\ket{0}$. Each error in the circuit yields an error mechanism of the form of Eq.~\eqref{eq:mechanism}, which occurs independently with a known probability. To reproduce the correct measurement statistics, one simply needs to apply the errors in order and then measure every readout qubit in the $X$-basis, which yields outcomes for the detectors and the observables. 

We summarize the discussion so far as follows.
\begin{theorem}
\label{thm:exactness}
Suppose that the rotations commute and that every detector and observable is deterministic in the absence of errors. Then the extended detector error model reproduces the joint distribution of the detectors and the observables, regardless of which errors occur.
\end{theorem}
\begin{proof}
The model yields an expression of the form of Eq.~\eqref{eq:expectation} with the same $B$ and $c$, by the choice of $M_g$, $f$, and $\chi$. Thus it suffices to show that the expectation value of the product of the $Q_g$ over $B$ in $\mathcal{C}\ket{0\cdots 0}$ equals that of the product of the $\mathcal{Z}_g$ over $B$ in the product state. If the former product is not a stabilizer of $\mathcal{C}\ket{0\cdots 0}$ up to a sign, both are zero. Otherwise, since it commutes with $R$, it stabilizes the output of the circuit in the absence of errors up to a sign. The $X$ operator on each readout qubit stabilizes the same state, so the two commute. Thus the product of the $\mathcal{Z}_g$ over $B$ has no $Z$ operator on any readout qubit, and the two expectation values agree by the choice of $G_g$, $H_g$, and $b_g$. Note that the model does not depend on $J$. Thus the same stabilizer state reproduces the expectation value of $X[J]$ for every $J$, and by Eq.~\eqref{eq:joint}, the joint distribution as well.
\end{proof}

A correction can be accommodated in the same way. Here a correction is an operator applied during the circuit, which may depend on the outcomes of the detectors measured before it. We consider corrections that, when pushed to the end of the circuit, become a Pauli times a product of $\pi/4$ rotations generated by products of the $Q_g$. Every Pauli correction is of this form, by Eq.~\eqref{eq:pushing}. In the model, such a correction is replaced in the same way as an error, i.e., by Eqs.~\eqref{eq:model_axis} and~\eqref{eq:mechanism}.
\begin{corollary}
\label{cor:correction}
Under the conditions of Theorem~\ref{thm:exactness}, the extended detector error model reproduces the joint distribution of the detectors and the observables, even in the presence of such corrections.
\end{corollary}
\begin{proof}
Let us fix the outcomes of all the readout qubits. This fixes every correction as well. Recall that no quantum gate acts on a readout qubit after it is measured. Thus each correction commutes with the $X$ operator of every detector measured before it. As such, the probability of obtaining these outcomes is the same as in a circuit without feedback, in which these corrections are always applied. In that circuit, the product of the errors and the corrections is again of the form discussed above, and thus the argument of Theorem~\ref{thm:exactness} applies. The same reasoning applies to the model.
\end{proof}

Both conditions of Theorem~\ref{thm:exactness} can be checked efficiently; see Appendix~\ref{sec:xdem_checking}. As such, for any circuit of the form described in Section~\ref{sec:tdepth_one_properties}, the compilation can be done efficiently. Moreover, since the state at hand at this point is a stabilizer state, its measurement statistics can also be reproduced efficiently~\cite{Aaronson2004}, as we describe below.

\subsection{Sampling and correction}
\label{sec:sampling}

We now describe how to sample from the extended detector error model. We refer to each sample as a \emph{shot}. In each shot, every error mechanism occurs independently with its own probability. The ones that occurred are applied in order. Their product is a Pauli times a product of rotations generated by the $\mathcal{Z}_g$, whose angles are multiples of $\pi/4$. If every angle is a multiple of $\pi/2$, this product is a Pauli. It simply flips some of the outcomes, as in the conventional detector error model. Otherwise, some of the outcomes are random. Since the state before the measurement is a stabilizer state, the outcomes are uniformly distributed over a coset of a subspace of $\F^n$~\cite{Aaronson2004}. Thus it suffices to find one outcome in this coset and to add a uniformly random element of the subspace to it. This is a linear algebra problem over $\F$, which involves only the rotations whose angles are odd multiples of $\pi/4$.
We may also postselect on some of the detectors, i.e., discard the shots in which one of them is flipped.

The extended detector error model can also be used for decoding. As usual, the main job of the decoder is to infer a correction from a given set of detector outcomes. The extended detector error model, just like the standard detector error model, is the information that the decoder can consume to make an informed decision. One interesting possibility here is that the correction may be a Clifford in general. Indeed, by Corollary~\ref{cor:correction}, we may use any correction of the form of Eq.~\eqref{eq:mechanism}, in which the rotations are generated by products of the $\mathcal{Z}_g$. Note that the state remains a stabilizer state after such a correction. Thus the sampling method above can be used in the presence of corrections as well. 

As an example, consider the model in Section~\ref{sec:example}. If the detector $b$ is not flipped, no error occurred, and no correction is needed. Otherwise, the error occurred. The outcome of the detector $a$ is then random. Without a correction, the outcome of the observable $L$ is random as well, and a Pauli correction cannot make it deterministic. However, after the detectors are measured, the remaining state is stabilized by $-X_LZ_{\gamma}$ if the outcome of $a$ is $+1$, and by $X_LZ_{\gamma}$ otherwise. Thus one can apply the $\mathsf{CZ}$ gate between $L$ and $\gamma$, followed by $Z_L$ if the outcome of $a$ is $+1$. Note that this $\mathsf{CZ}$ gate is, up to a phase, a product of $\pi/4$ rotations generated by $Z_L$, $Z_{\gamma}$, and $Z_LZ_{\gamma}$. Each of these is a product of the $\mathcal{Z}_g$ of this model, and thus Corollary~\ref{cor:correction} applies. After this correction, the outcome of $L$ is $+1$ with probability one. Thus the logical error rate is zero, whereas it is $p/2$ without a correction.

\subsection{Performance}
\label{sec:comparison}

We now report the cost of building the extended detector error model and of sampling from it, using $\texttt{xtim}$. The package is available at \url{https://github.com/ikim-quantum/xtim} and can be installed from PyPI. We consider magic state preparation circuits taken from public benchmarks~\cite{cliffbench,Cercelescu2026merlin,Wang2026magna}, under circuit-level noise of strength $p=10^{-3}$; see Table~\ref{tab:performance}. For comparison, we also include a surface code memory circuit, which has no $T$-gates. In $\texttt{xtim}$, the detectors and the observables are declared in the circuit, as in \texttt{stim}. If one of them is not deterministic in the absence of errors, $\texttt{xtim}$ reports an error instead of building the model.\footnote{$\texttt{xtim}$ can also sample a circuit directly, without building the model. In that case, the detectors and the observables need not be deterministic.} For this reason, we modified some of the circuits so that every detector and observable is deterministic in the absence of errors. Specifically, for the $\mathbb{RP}^2$ cultivation circuit and the code switching circuits, we appended the inverse of the ideal logical circuit, without noise, before the final measurement. The model is built once for each circuit, which takes from under a millisecond to a few seconds. We then sample from it on a single thread. Each shot returns the outcomes of all the detectors and the observables. We report the time per shot, with and without postselection on every detector. All the times were measured on a laptop with an Apple M3 Max processor, and each of them is the best of five runs.

\begin{table}[t]
    \centering
    \small
    \begin{adjustbox}{max width=\textwidth}
    \begin{tabular}{@{}lrrrrrrrrr@{}}
        \hline
         & & & & & & \multicolumn{2}{c}{all shots ($\mu$s)} & \multicolumn{2}{c}{postselected ($\mu$s)} \\
        circuit & qubits & $T$-gates & detectors & mechanisms & build (ms) & $\texttt{xtim}$ & other & $\texttt{xtim}$ & other \\
        \hline
        $15$-to-$1$ distillation~\cite{Bravyi2005} & $30$ & $30$ & $4$ & $15$ & $0.6$ & $0.0020$ & $0.0071^{\mathrm{c}}$ & $0.0026$ & $0.023^{\mathrm{c}}$ \\
        Cultivation~\cite{Gidney2024cultivation}, $d=3$ & $22$ & $29$ & $20$ & $473$ & $3.8$ & $0.020$ & $0.042^{\mathrm{t}}$ & $0.012$ & $0.035^{\mathrm{t}}$ \\
        Cultivation~\cite{Gidney2024cultivation}, $d=5$ & $61$ & $91$ & $107$ & $3243$ & $30$ & $0.14$ & $0.92^{\mathrm{t}}$ & $0.038$ & $0.060^{\mathrm{t}}$ \\
        Cultivation, $\mathbb{RP}^2$ code~\cite{Chen2025rp2}, $d=5$ & $87$ & $102$ & $132$ & $3854$ & $29$ & $0.20$ & $14^{\mathrm{c}}$ & $0.049$ & $0.13^{\mathrm{c}}$ \\
        Fold-transversal~\cite{Sahay2026fold,Wan2026exact}, $d=5$ & $97$ & $90^{*}$ & $118$ & $4731$ & $233$ & $0.18$ & $10^{\mathrm{t}}$ & $0.047$ & $0.14^{\mathrm{c}}$ \\
        Code switching, $[[27,3,3]]$~\cite{Li2026dimjump,Cercelescu2026merlin} & $135$ & $420$ & $72$ & $13074$ & $228$ & $0.89$ & $1100^{\mathrm{m}}$ & $0.076$ & $930^{\mathrm{m}}$ \\
        Code switching, $[[81,3,5]]$~\cite{Li2026dimjump,Cercelescu2026merlin} & $405$ & $1176$ & $234$ & $84372$ & $3000$ & $8.3$ & $15000^{\mathrm{m}}$ & $0.56$ & $14000^{\mathrm{m}}$ \\
        Surface code memory, $d=7$ & $118$ & $0$ & $336$ & $5471$ & $14$ & $0.033$ & $0.063^{\mathrm{t}}$ & $0.033$ & $0.063^{\mathrm{t}}$ \\
        \hline
    \end{tabular}
    \end{adjustbox}
    \caption{Number of error mechanisms in the extended detector error model, the cost of building it, and the time per shot on a single thread, at $p=10^{-3}$. The number of $T$-gates includes the ones in the logical measurement. The columns labeled ``other'' are the fastest of the other simulators, which is Clifft (c), tsim (t), or Merlin (m). ($^{*}$This circuit also contains $40$ $\mathsf{CCZ}$ gates.)}
    \label{tab:performance}
\end{table}

We also compare $\texttt{xtim}$ with other simulators of Clifford+$T$ circuits, namely Clifft~\cite{Chase2026clifft}, tsim~\cite{Haenel2026tsim}, SymFT~\cite{Fang2026symft}, and Merlin~\cite{Cercelescu2026merlin}. Each simulator is given the same circuit and returns the detectors and the observables of every shot, with a limit of $300$ seconds. For each circuit, we report the fastest of these simulators; see the columns labeled ``other'' in Table~\ref{tab:performance}. Without postselection, $\texttt{xtim}$ is faster than the other simulators by a factor between $2$ and $70$, except for the two code switching circuits. For these circuits, Merlin is the only other simulator that completes, and it is slower by three orders of magnitude. With postselection, $\texttt{xtim}$ is faster by a factor between $1.6$ and $9$, and by four orders of magnitude for the code switching circuits. We used $\texttt{xtim}$ 4.3.0, Clifft 0.14.0, tsim 1.1.0, SymFT 2026.10.8, and Merlin 0.2.0.

We also ran Magna 0.2.0~\cite{Wang2026magna}, which does not return the outcomes of individual shots but estimates the acceptance and logical error rates directly. With postselection, it takes between $5$ and $52$ microseconds per shot on these circuits. This is faster than Merlin on the code switching circuits, and slower than $\texttt{xtim}$ by two to three orders of magnitude on all of them.

\section{Discussion}
\label{sec:discussion}

We proposed an extension of the detector error model for Clifford+$T$ circuits whose rotations commute. Such a circuit family appears to be broad enough to include a large class of magic state preparation circuits. We found that the decoding problem can be reformulated purely in terms of stabilizer operations, despite the presence of $T$-gates. The most immediate upshot of this approach is twofold: (i) verifying the correctness of the magic state preparation circuit by ensuring that the detector and logical observable measurements are deterministic and (ii) sampling such circuits at speed. Looking forward, it is natural to ask how to design decoders in the presence of $T$-gates that can utilize the extra information present in the extended detector error model. We leave that for future work.

\vspace{1em}
\noindent\textbf{AI statement.} I used Claude Opus 5.5 and Claude Fable 5.2 to develop $\texttt{xtim}$. The same agents were used to run the numerical experiments and to edit the manuscript.

\section*{Acknowledgements}
I thank Tom Scruby, Julio Magdalena de la Fuente, and Samyak Surti for helpful discussions, and \c{S}erban Cercelescu and Mark Koch for pointing out the memory issues of the earlier versions of $\texttt{xtim}$. I acknowledge support from the Advanced Scientific Computing Research program in the Office of Science of the Department of Energy (DE-SC0026109).

\bibliographystyle{quantum}
\bibliography{refs}

\appendix

\section{Checking the conditions efficiently}
\label{sec:xdem_checking}

In this appendix, we explain how the two conditions of Theorem~\ref{thm:exactness} can be checked. The first is that the rotations commute. The second is that every detector and observable is deterministic in the absence of errors.

The first condition can be checked efficiently; see Section~\ref{sec:tdepth_one_properties}. For the second condition, we use the Clifford of Section~\ref{sec:xdem} that maps $\mathcal{C}\ket{0\cdots 0}$ to a product state. It maps $Q_g$ to $(-1)^{b_g}Z[G_g]Z[H_g]$. If the gauge qubits are in the computational basis state labeled by $u\in\F^r$, the value of $Q_g$ is $(-1)^{b_g+G_g\cdot u}$, because the hidden qubits are in $\ket{0}$. Moreover, since the gauge qubits are in $\ket{+}$, the expectation value of a diagonal operator is its average over $u$.

We now explain how to determine whether the measurement outcome of a Pauli operator $O$, such as the $X$ operator on a readout qubit, is deterministic. We denote by $A$ the set of $g$ such that $Q_g$ anticommutes with $O$. We look for a set $S$ such that $O\prod_{g\in S}Q_g$ stabilizes $\mathcal{C}\ket{0\cdots 0}$ up to a phase, which can be done efficiently. If there is no such set, the expectation value of $O$ in the output of the circuit is zero, and the outcome is random. Otherwise, the expectation value of $O$ is the average of $i^{\Phi(u)}$ over $u$ up to a constant phase, where
\begin{equation}
    \Phi(u) = 2\,[G_S\cdot u] + \sum_{g\in A} \sigma_g\,[b_g+G_g\cdot u] \pmod 4.
    \label{eq:det_phase}
\end{equation}
Here $[x]\in\{0,1\}$ denotes the bit $x$ viewed as an integer, and $G_S$ is the sum of the $G_g$ over $g\in S$ modulo $2$. This follows from conjugating $O$ by $R$, which yields $R^{\dagger}OR=O\prod_{g\in A}e^{-i\frac{\pi}{4}\sigma_gQ_g}$. Up to constant phases, each rotation contributes $i^{\sigma_g[b_g+G_g\cdot u]}$ and $O$ contributes $(-1)^{G_S\cdot u}$.

Thus the outcome is deterministic if and only if $\Phi$ is constant. To check this, we expand $\Phi$ as a multilinear polynomial in $u_1,\dots,u_r$, using $u_j^2=u_j$. Then $\Phi$ is constant if and only if every non-constant coefficient vanishes modulo $4$. This expansion can be done efficiently because of the following identity:
\begin{equation}
    [x_1+\dots+x_s]=\sum_{I\neq\emptyset}(-2)^{|I|-1}\prod_{a\in I}x_a,
\end{equation}
where $I$ ranges over the nonempty subsets of $\{1,\dots,s\}$ and the sum on the left is modulo $2$. Thus the terms of degree three or more vanish modulo $4$, and $\Phi$ is a polynomial of degree at most two in $u_1,\dots,u_r$. It has $O(r^2)$ coefficients, each of which can be computed by summing over the terms of Eq.~\eqref{eq:det_phase}.

We remark that the outcome may be deterministic but equal to $-1$. In that case, the sign can be absorbed into the definition of the detector or the observable, so that the corresponding readout qubit is in $\ket{+}$ in the absence of errors, as assumed in Section~\ref{sec:xdem}.

\end{document}